\documentclass[
  reprint,            
  aps,pra,
  superscriptaddress,
  nofootinbib,
  floatfix,
  longbibliography,
]{revtex4-2}

\usepackage[T1]{fontenc}
\usepackage[utf8]{inputenc}
\usepackage{lmodern}
\usepackage{microtype}
\usepackage{amsmath,amssymb}
\usepackage{graphicx}
\usepackage{siunitx}
\usepackage{xcolor}
\usepackage[colorlinks=true,linkcolor=blue,citecolor=blue,urlcolor=blue]{hyperref}
\usepackage{lineno}

\begin{document}

\title{Ultralow-loss near-visible and near-infrared lithium tantalate photonics for broadband electro-optic comb generation}

\author{Danxian Liu}
\thanks{These authors contributed equally to this work.}
\affiliation{John A. Paulson School of Engineering and Applied Sciences, Harvard University, Cambridge, MA, USA}

\author{Yunxiang Song}
\thanks{These authors contributed equally to this work.}
\affiliation{John A. Paulson School of Engineering and Applied Sciences, Harvard University, Cambridge, MA, USA}

\author{Andrea Cordaro}
\affiliation{John A. Paulson School of Engineering and Applied Sciences, Harvard University, Cambridge, MA, USA}

\author{Norman Lippok}
\affiliation{John A. Paulson School of Engineering and Applied Sciences, Harvard University, Cambridge, MA, USA}

\author{Hyeon Hwang}
\affiliation{John A. Paulson School of Engineering and Applied Sciences, Harvard University, Cambridge, MA, USA}

\author{Marko Lončar}
\email{loncar@seas.harvard.edu}
\affiliation{John A. Paulson School of Engineering and Applied Sciences, Harvard University, Cambridge, MA, USA}

\begin{abstract}
Integrated electro-optics and electro-optic frequency combs (EOCs) operating at wavelengths shorter than the telecommunications band promise compact and scalable light sources for biophotonics, precision spectroscopy, and ultrafast science. However, X-cut thin-film lithium niobate (TFLN), the leading integrated electro-optics platform, faces a fundamental challenge in this spectral region: its strong in-plane birefringence causes quasi-transverse-electric and quasi-transverse-magnetic modes to hybridize, producing parasitic polarization conversion in waveguide circuits and perturbing resonance frequencies and integrated dispersion in resonant cavities. These effects substantially constrain the photonic design space, and the realization of integrated resonant EOCs pumped at wavelengths below the telecommunications band remains an outstanding challenge. Here, we demonstrate X-cut thin-film lithium tantalate (TFLT) as a platform that addresses this challenge, combining an absence of birefringence-induced mode hybridization with low optical losses and efficient electro-optic modulation at near-visible and near-infrared wavelengths. Specifically, we fabricate racetrack resonators featuring clean parabolic integrated dispersion profiles and average intrinsic quality factors of $4.39 \cdot 10^6$ and $2.72 \cdot 10^6$ near 780 and 1060 nm, respectively. We operate a single waveguide-based EOC over a pump wavelength range exceeding an optical octave, and we experimentally observe enhanced electro-optic modulation efficiency at shorter wavelengths. Finally, we demonstrate, for the first time, integrated resonant EOC generation at center wavelengths near 780 and 1060 nm, with each comb spanning more than 40 nm in total bandwidth and having microwave-rate line spacings of 30.495 and 31.3318 GHz, respectively. Beyond EOCs, our results establish X-cut TFLT as a viable platform for short-wavelength and energy-efficient resonant electro-optics on a chip, with implications for previously voltage-limited applications such as synthetic frequency dimension photonics, optoelectronic oscillators, and quantum transducers.
\end{abstract}

\maketitle

\section{Introduction}
Integrated electro-optics \cite{hu2025integrated} enables high-speed electrical control of light in compact devices, advancing optical communications \cite{xu2022dual}, signal processing \cite{feng2024integrated}, metrology \cite{shamsansari2022thin}, and quantum technologies \cite{zhu2022spectral}. As key enablers of these applications, electro-optic frequency combs (EOCs) combine the strong electro-optic interaction and low optical loss in integrated photonics to generate broad spectra of coherent optical lines with low energy consumption \cite{kourogi1993wide, zhang2019broadband, rueda2019resonant, hu2022high, stokowski2024integrated, song2026universal, lei2025strong}. The operational simplicity of EOCs also supports their robust performance: frequency mixing between optical and microwave fields in a waveguide or resonator generates equally spaced comb lines around an optical pump frequency, with a spacing set by the microwave drive frequency, directly linking the optical and microwave frequency domains \cite{xiao2008toward,parriaux2020electro}. 

Despite their demonstrated advantages, integrated EOCs centered at wavelengths below the telecommunications band are limited, partly because electro-optic platforms are less developed at those wavelengths. X-cut thin-film lithium niobate (TFLN), as the most established platform thus far, faces several challenges at shorter wavelengths. In the context of EOC generation, its substantial birefringence and polarization mode-mixing, as well as relatively high optical losses, distort the comb shape and limit comb span scaling  \cite{zhang2025ultrabroadband}, while its large photorefractive effect leads to comb power instabilities \cite{xu2021mitigating, ren2025photorefractive}. Indeed, previous demonstrations of waveguide-based TFLN EOCs at near-visible wavelengths exhibited comb spectra that deviated from theoretical predictions and relied on magnesium-oxide-doped wafers to suppress photorefractive instabilities \cite{renaud2023sub}, while resonator-based EOCs at these wavelengths have not yet been demonstrated.

On the other hand, chip-scale frequency combs covering shorter-than-telecom wavelength bands are of increasing scientific and technological interest, positioned to expand the application space of integrated photonics. For example, frequency combs near 1060 nm are relevant to optical coherence tomography \cite{luo2026broadband, unterhuber2005vivo} and astronomical spectrograph calibration \cite{metcalf2019stellar}. Near 780 nm, frequency combs provide access to the rubidium transitions relevant to compact optical frequency references and clocks \cite{newman2019architecture}, and extending comb operation to even shorter wavelengths would enable access to additional atomic transitions \cite{ niffenegger2020integrated, mehta2020integrated} and support underwater communications and sensing \cite{guo2026robust}. Extensive efforts to extend other types of integrated frequency combs (such as Kerr combs) to shorter wavelengths underscore not only the demand for such sources but also the challenges involved, including high optical power thresholds and increasingly stringent dispersion requirements for Kerr comb generation \cite{lee2017towards, karpov2018photonic, liu2025nearvisible}. In stark contrast, the electro-optic efficiency (defined as the inverse of the voltage required to induce a $\pi$ phase shift of light) scales inversely with optical wavelength. This scaling intrinsically favors EOC generation at shorter wavelengths to achieve high modulation depth and motivates further development in this spectral regime \cite{xue2023full}.

Here we demonstrate an X-cut thin-film lithium tantalate (TFLT) platform that overcomes the aforementioned challenges of X-cut TFLN, and show broadband waveguide- and resonator-based EOC generation at near-visible and near-infrared wavelengths. Operating a single TFLT phase modulator across more than an octave of pump wavelengths (765-1640 nm) and at different microwave frequencies, we verified that V$_\pi$ scales approximately linearly with wavelength and confirmed the intrinsic advantage of integrated electro-optics at short wavelengths. We further demonstrate resonator-based EOCs centered at 780 and 1088 nm, featuring more than 40 nm of spectral bandwidth in each case. These are enabled by the mode-hybridization-free integrated dispersions and low optical losses (high quality factors) of our TFLT resonators. Specifically, our racetrack resonators feature clean parabolic integrated dispersions and mean intrinsic quality factors of 4.39  $\cdot 10^6$  near 780 nm and 2.72 $\cdot 10^6$ near 1060 nm, record highs for TFLT in both regimes. Our results establish X-cut TFLT as a practical platform for chip-scale frequency comb generation and, more broadly, (resonant) integrated electro-optics at wavelengths below the telecommunications band.

\section{Birefringence limits of TFLN and TFLT}
\begin{figure*}[t]
\centering
\includegraphics[width= 0.9 \linewidth]{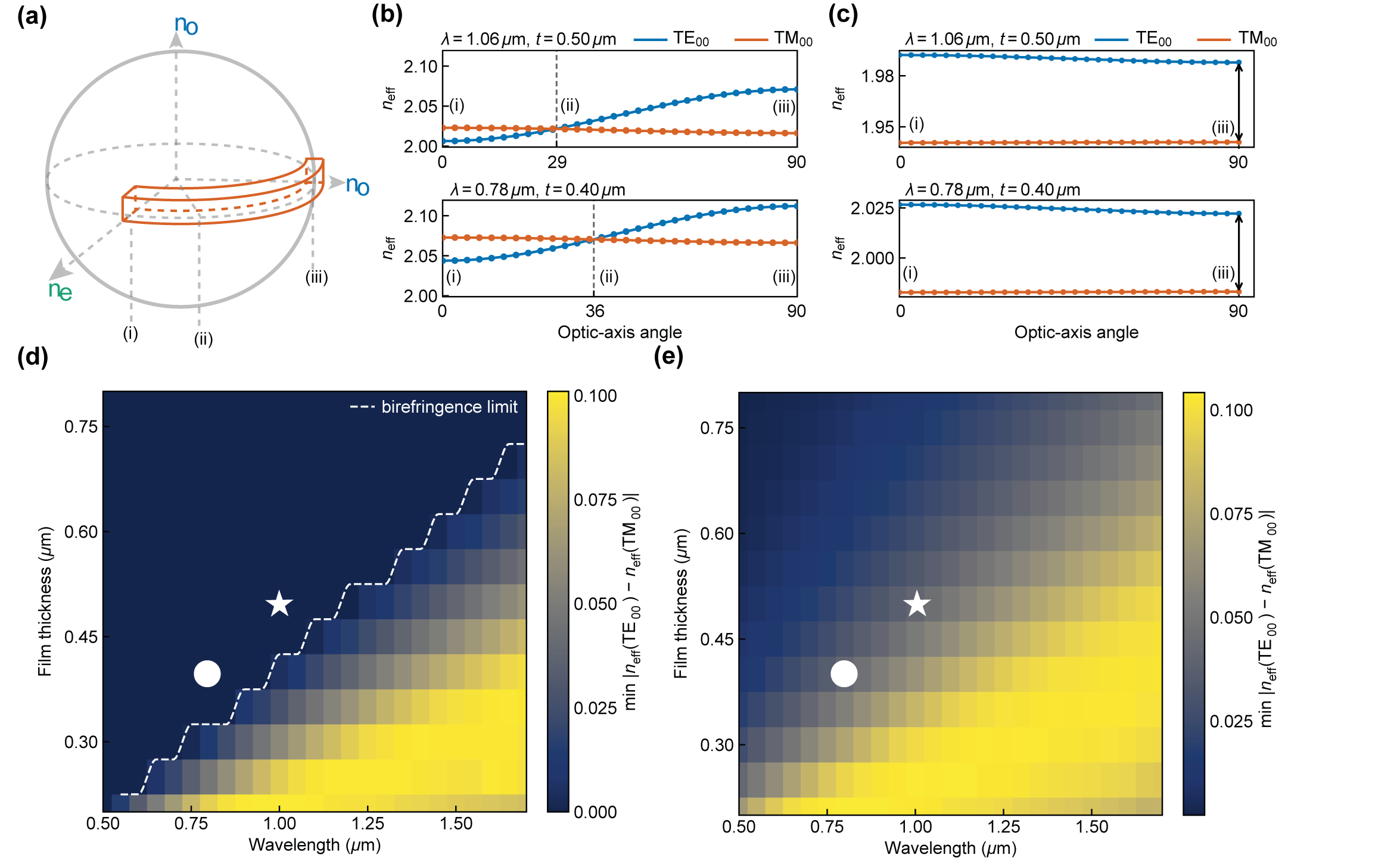}
\caption{\textbf{Conceptual illustration and simulations of the birefringence limit in X-cut TFLN and TFLT.}
\label{fig:fig1}
\textbf{(a)} Schematic of the optical index ellipsoid and waveguide orientation for an X-cut film. In an X-cut film, the crystal $\textit{y}$ and $\textit{z}$ axes lie in the film plane, with refractive indices $n_o$ and $n_e$, respectively. As light propagates through a 90-degree in-plane bend, its propagation direction rotates relative to the fixed crystal axes, so the refractive indices experienced by the fundamental quasi-TE and quasi-TM modes change as the waveguide rotates. Points (i) and (iii) correspond to 0 and 90 degrees, respectively. 
\textbf{(b, c)} Simulated effective indices of TFLN’s (b) and TFLT’s (c) fundamental quasi-TE and quasi-TM modes as a function of propagation angle at 780 and 1060 nm wavelengths for the waveguide geometries in (d, e), respectively. For TFLN (b), at angle (ii), the effective indices of the TE and TM modes cross, which means birefringence-induced TE/TM mode hybridization can occur; however, such crossing is not observed for TFLT (c). The minimum absolute difference between the effective indices of the fundamental quasi-TE and quasi-TM modes is marked by the arrow in (c), which is the value mapped in the colormap in (d, e).
\textbf{(d, e)}  Colormap of the minimum absolute effective-index separation between the fundamental quasi-TE and quasi-TM branches over all propagation angles, as a function of wavelength and total film thickness for TFLN (d) and TFLT (e).  The separation is set to zero wherever a crossing occurs. The white dashed line marks the onset of TE/TM mode hybridization, which we designate the birefringence limit. For the simulated geometries, films above this boundary permit TE/TM phase matching at certain propagation angles and are therefore susceptible to polarization hybridization. Note that all simulations assume an etch depth of half the film thickness, a sidewall angle of 68$^\circ$, a 1-$\mu$m-thick oxide top cladding, and a waveguide width equal to the vacuum wavelength. The circle and star mark the film thicknesses used for resonator-based EOC generation in this work, at 780 nm (400-nm-thick film) and 1060 nm (500-nm-thick film), respectively.}
\end{figure*}

In TFLN and TFLT, an X-cut crystal orientation allows the quasi-transverse-electric (TE) mode to utilize the $r_{33}$ EO coefficient \cite{hu2025integrated}. However, because the crystallographic $\textit{z}$-axis (optical axis)  then lies in-plane and the materials are uniaxial, the refractive indices seen by the TE mode depend on its propagation direction. Specifically, as a waveguide bends around the out-of-plane crystallographic $x$-axis (Fig. \ref{fig:fig1}(a)), the TE polarization rotates relative to the crystallographic $y$ and $z$ axes. Its effective index $n_{eff}$ therefore varies between an $n_e$-like value for propagation along $y$ (point (i)) and an $n_o$-like value for propagation along $z$ (point (iii)). The quasi-transverse-magnetic (TM) mode, polarized predominantly along the crystallographic $x$-axis, experiences $n_o$ for all propagation directions, so its effective index stays nearly fixed. As shown in Fig. \ref{fig:fig1}(b) (taking representative configurations of X-cut TFLN as examples), when the TE and TM branches cross at some propagation angle (point (ii)), any symmetry breaking from the sidewall angle, residual slab, and fabrication imperfections can hybridize the two mode families. In a waveguide bend, this hybridization causes parasitic mode conversion and mode interference. In a resonator, this hybridization introduces frequency-dependent phase shifts and perturbs the resonance frequencies and integrated dispersion profiles, while it also causes polarization-conversion-induced excess loss. Since bends are unavoidable in photonic circuits and resonators, maintaining separation between the fundamental quasi-TE and quasi-TM branches throughout a bend helps suppress polarization hybridization and the associated spectral perturbations. Note that this is automatically satisfied for isotropic materials such as silicon and silicon nitride; in birefringent materials we refer to this added requirement as the birefringence constraint.

The birefringence constraint can be satisfied by tuning the waveguide geometry, further explained below. In a thin film, the TM mode, whose electric field is predominantly normal to the film plane, extends further into the low-index cladding and therefore has a lower effective index than the TE mode. When the film is thin enough, the cladding index contributes more to the effective index of the TM branch, and it stays below the TE branch for every propagation direction. This geometric contribution to the TM mode effective index, however, depends heavily on the optical confinement: increasing the film thickness, or decreasing the wavelength, strengthens confinement and therefore weakens this geometric contribution. Remaining crossing-free between the TE/TM branches at shorter wavelengths therefore necessitates thinner films. And because the TFLN material birefringence grows larger towards the visible wavelengths, the range of permissible film thicknesses becomes extremely stringent.

Figure \ref{fig:fig1}(d) illustrates this picture. In Fig. \ref{fig:fig1}(d), we numerically compute for X-cut TFLN the effective indices of the fundamental TE and TM  modes across all propagation directions, and for film thicknesses from 200 to 800 nm and wavelengths from 0.5 to 1.7 $\mu$m. The color scale shows the minimum TE/TM effective-index separation over all directions (for example, as marked by the arrow in Fig. \ref{fig:fig1}(c)), with zero indicating a crossing (for example, point (ii) in Fig. \ref{fig:fig1}(b)). The white dashed line marks the largest film thickness for which the TE/TM branches still remain separated, which we term the birefringence limit. In X-cut TFLN, the crossing-free regime narrows rapidly towards shorter wavelengths. We experimentally observe signatures of such polarization hybridization in a 400-nm-thick X-cut TFLN waveguide and racetrack resonator near 780 nm, where coupling between the fundamental TE and TM modes introduces high-extinction oscillations in the waveguide transmission and strong periodic perturbations to the resonator integrated dispersion (see Supplementary Information \ref{bi_tfln} and Fig. \ref{fig:figS6}).

For shorter-wavelength operation, maintaining well-separated TE/TM branches across all propagation directions in X-cut TFLN is critical but would require progressively thinner films. This comes with a few tradeoffs. If the TE mode is of interest, weaker vertical confinement in very thin films pushes the mode into the surrounding cladding, which makes the dispersion highly normal (see Supplementary Information \ref{dispersion}) and increases loss contributions from interface defects and intrinsic film-thickness nonuniformity. Exacerbated effects of thickness nonuniformity in thinner stacks also complicate the realization of other fundamental photonics devices, such as periodically poled lithium niobate \cite{chen2023adapted} and Bragg gratings \cite{song2026ultrafast}. Perhaps most importantly, reduced confinement in the electro-optic material lowers the effective electro-optic coefficient and therefore electro-optic efficiency.

On the other hand, X-cut TFLT has roughly an order of magnitude smaller material birefringence \cite{zhang2025ultrabroadband, wang2024lithium}, and therefore the range of permissible film thicknesses is expected to be much broader than that for X-cut TFLN, at a given wavelength. As shown in Fig. \ref{fig:fig1}(e), the birefringence limit is not reached for any combination of film thickness and wavelength considered. The stark contrast between Fig. \ref{fig:fig1}(d) and Fig. \ref{fig:fig1}(e) quantitatively shows that X-cut TFLT allows for the use of thick films that provide strong optical confinement at short wavelengths while remaining free of TE/TM hybridization, a regime inaccessible to X-cut TFLN within the simulated geometry family. In the next section, we evaluate our arguments and simulations above by fabricating racetrack resonators in thick X-cut TFLT films.

\section{Mode-hybridization-free, ultralow-loss TFLT resonators}
\begin{figure*}[t]
\centering
\includegraphics[width= 0.9 \linewidth]{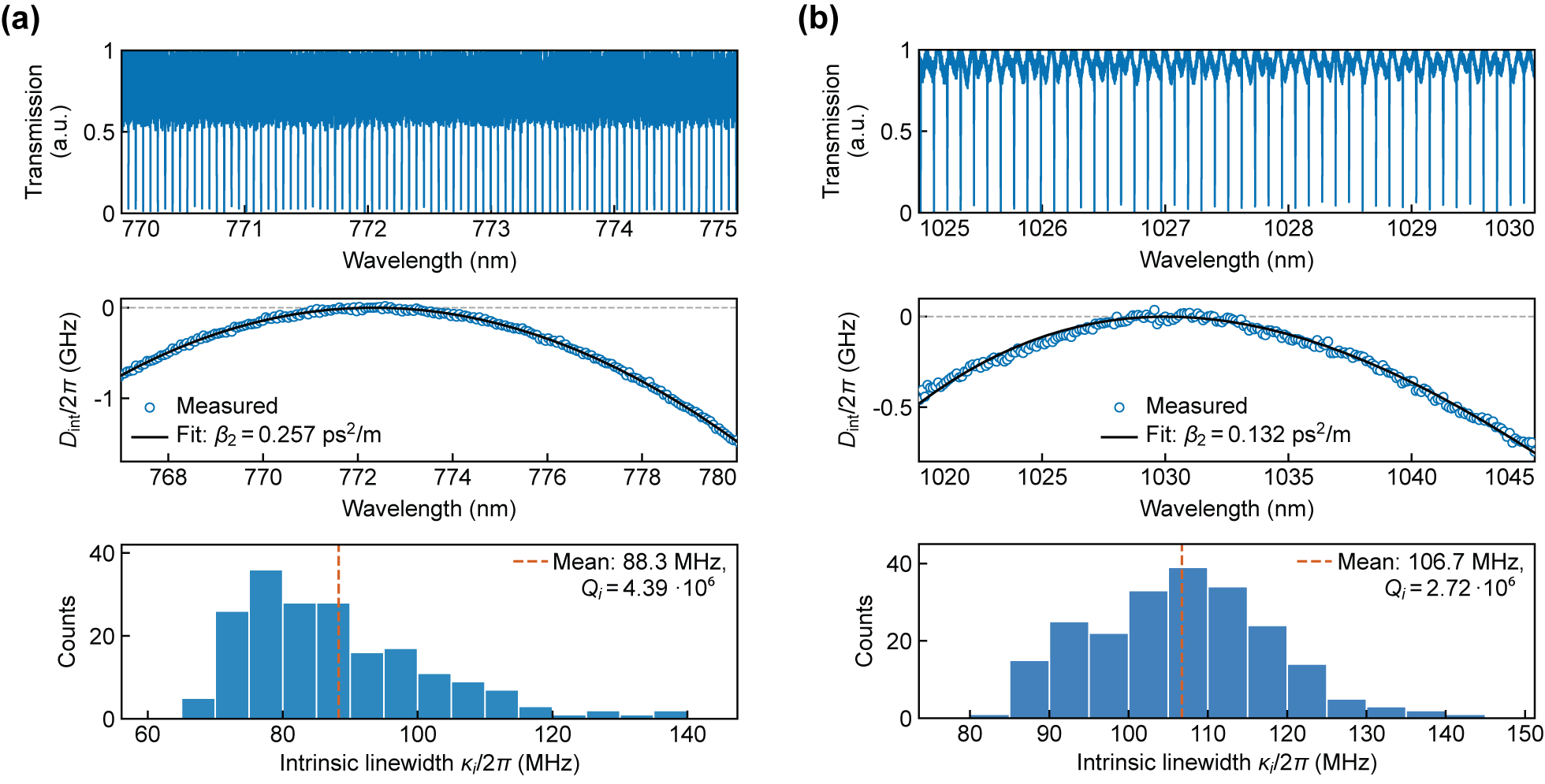}
\caption{\textbf{Mode-hybridization-free, low-loss X-cut TFLT resonators at shorter-than-telecom wavelengths.}
\label{fig:fig2}
Linear characterization of racetrack resonators near 780 nm (a) and 1060 nm (b). Top subpanels show normalized transmission spectra zoomed-in over 5-nm-wide windows: 770-775 nm (a) and 1025-1030 nm (b), showing a single, near critically coupled family of fundamental quasi-TE resonances. Middle subpanels show integrated dispersions $D_{int}/2\pi$  plotted versus wavelength, extracted from the measured resonance wavelengths (blue points) with corresponding  parabolic fits (black lines). The  $D_{int}/2\pi$ curves show no mode crossings over the measured wavelength ranges.  Bottom subpanels show histograms of intrinsic linewidths $\kappa_i/2\pi$ extracted from Lorentzian fits to 192 and 218 resonances (5 MHz bins), with mean values of 88.3 MHz and 106.7 MHz, corresponding to intrinsic quality factors of  $4.39\cdot 10^6$ and $2.72  \cdot 10^6$ in (a) and (b), respectively. }
\end{figure*}

Figure \ref{fig:fig2} shows representative normalized transmission spectra and integrated dispersion $D_{int}/2\pi$ for two X-cut TFLT racetrack resonators, designed for near-critical coupling around 780 and 1060 nm wavelengths. The zoomed-in transmission spectra across 5-nm-wide windows of both devices clearly show a single mode family (fundamental quasi-TE mode). Both resonators exhibit smooth parabolic integrated dispersion profiles over the entire scanning range, and importantly, there are no integrated dispersion perturbations characteristic of mode hybridization with other families of modes. By fitting individual resonance lineshapes, we find that both devices exhibit low intrinsic losses, with mean intrinsic quality factors ($Q_i$) of $4.39 \cdot 10^6 $ in the 767-780 nm range and $2.72 \cdot 10^6$ in the 1020-1045 nm range. These results support our prediction that resonators on the X-cut TFLT platform are compatible with broadband, low-loss operation at near-visible and near-infrared wavelengths, all while maintaining thick film stacks that enable large optical mode confinement within the electro-optic material. 

\section{Octave-spanning operation of a waveguide-based EOC}
\begin{figure}
\centering
\includegraphics[width= 0.9 \linewidth]{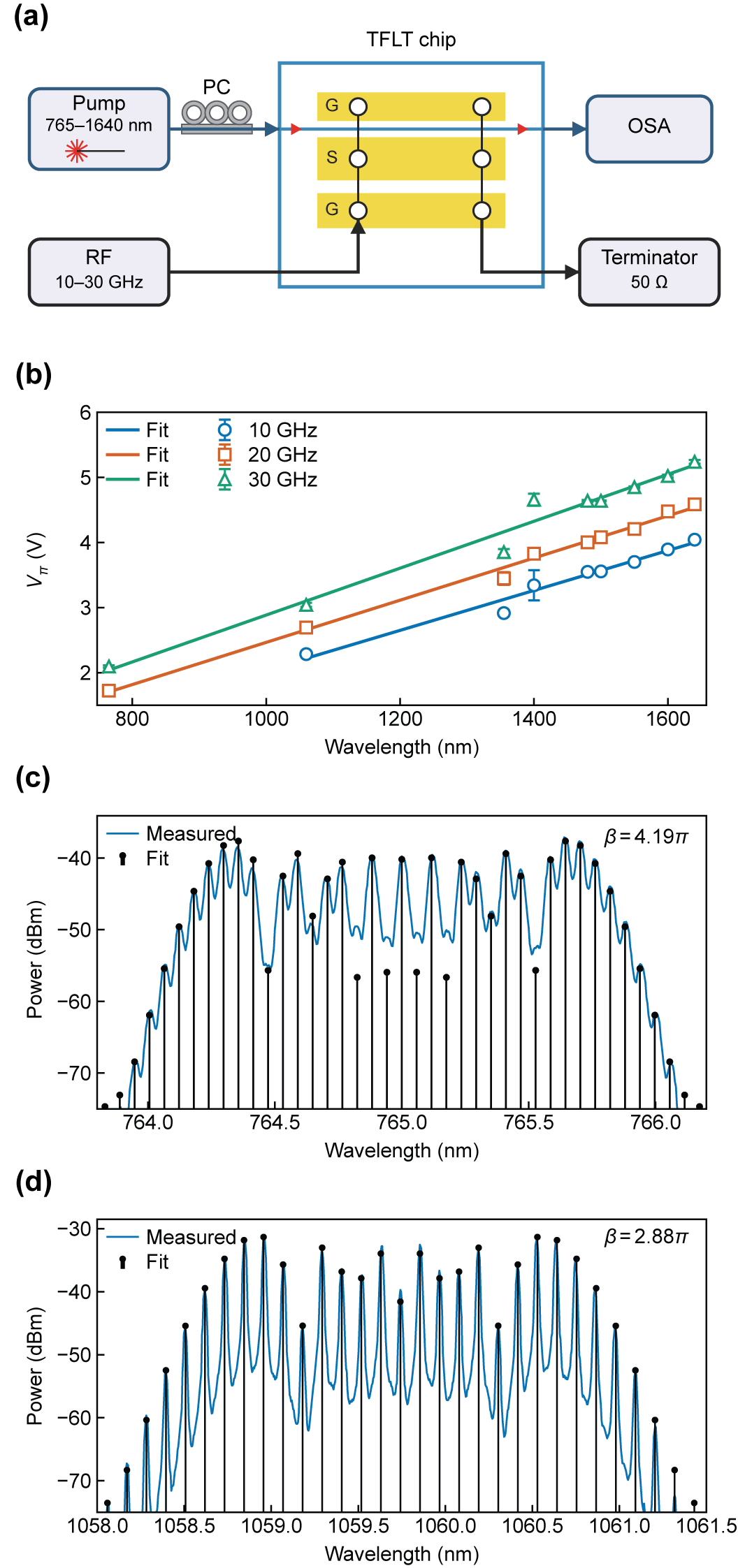} 
\caption{\textbf{Experimental observation of electro-optic efficiency scaling across octave-separated wavelengths.}
\label{fig:fig3}
\textbf{(a)} Schematic of the measurement setup. The pump laser varies over an octave in pump wavelength, using four different lasers (see Supplementary Information \ref{methods}). The laser light is coupled into the chip through a lensed fiber. The device uses traveling-wave electrodes. The RF drive co-propagates with the optical signal, and the other end is terminated by an external 50 $\Omega$ terminator. The output is then directed to an optical spectrum analyzer (OSA). \textbf{(b)}  Measured half-wave voltage $V_\pi$ of a single waveguide-based EOC at RF frequencies of 10, 20, and 30 GHz (blue, orange, and green), over more than an octave span of optical wavelengths (765-1640 nm). Error bars indicate the fit uncertainty and lines are linear fits to the data points.  \textbf{(c, d)} Measured EOC spectra (blue) near 765 nm (c) and 1060 nm (d), driven with an RF frequency of 30 GHz under identical on-chip RF power of 28.84 dBm. The fitted sideband powers (black stem plots) and corresponding modulation depths  are indicated. The measured spectra are distortion-free and show excellent agreement with expected Bessel function distributions. }
\end{figure}

Extending integrated EOCs to shorter wavelengths offers two advantages. The first follows directly from a phase accumulation argument. Across an EO interaction length $L$, the optical phase shift is $\phi = (2\pi/\lambda) \cdot \Delta n_{eff} \cdot L$, where $\lambda$ is the vacuum wavelength and $\Delta n_{eff}$ is the EO-induced index change that is proportional to applied voltage $V$. It can be seen that to shift the phase by $\pi$, the voltage required scales as $V_\pi \propto \lambda$. In other words, shorter wavelengths can reach larger modulation depths for a given voltage budget and thus feature higher electro-optic efficiencies. 

The second advantage is geometric: at shorter wavelengths, optical confinement is achieved with smaller waveguide cross sections, allowing for narrower waveguide widths. Therefore, electrode gaps can be reduced while maintaining low metal absorption losses. This feature increases the RF field values within the waveguide, leading to greater $\Delta n_{eff}$ per volt. Note that this geometric contribution is distinct from the explicit linear dependence of $V_\pi$  on $\lambda$ discussed in the previous paragraph.

To experimentally observe the explicit wavelength dependence of $V_\pi$, we operated a single X-cut TFLT waveguide-based traveling-wave EOC, with fixed geometry of a metal gap of 5 $\mu$m and a length of 2 cm (see Supplementary Information \ref{methods}), across distinct optical wavelengths spanning more than an octave (765 - 1640 nm). The device cross section and parameters are shown in  Fig. \ref{fig:figS1}. We applied 10, 20, and 30 GHz RF modulation at low powers to the device and generated EOCs centered around pump wavelengths of 765, 1060, 1355, 1400, 1480, 1500, 1550, 1600, and 1640 nm. The measurement setup is shown in Fig. \ref{fig:fig3}(a). For each combination, we extracted $V_\pi$ by fitting the generated EOC envelope (see Supplementary Information \ref{methods}). 

As shown in Fig. \ref{fig:fig3}(b), the measured $V_\pi$ for each modulation frequency increases approximately linearly with wavelength (solid line is the linear fit), consistent with the expected linear scaling, and small deviations may arise from wavelength dependencies in refractive index, electro-optic coefficient, and microwave-optical overlap factor.  For example, at 30 GHz, $V_\pi$ increased from 2.09 V at 765 nm to 3.04 V at 1060 nm to 5.24 V at 1640 nm.  At 20 GHz, $V_\pi$ increased from 1.72 V at 765 nm to 2.69 V at 1060 nm to 4.59 V at 1640 nm.   At 10 GHz, $V_\pi$ increased from 2.29 V at 1060 nm to 4.04 V at 1640 nm (note that the OSA cannot clearly resolve 10 GHz around 765 nm). The higher $V_\pi$ values at higher modulation frequencies are largely due to increased microwave losses, impedance mismatch, and RF–optical velocity mismatch at those frequencies. A more comprehensive study of $V_\pi$ values against RF frequencies can be seen in Fig. \ref{fig:figS4}. Nevertheless, these measurements confirm the short-wavelength modulation advantage of integrated electro-optics. Note that this is the first time, to our knowledge, that a single waveguide-based EOC has been successfully operated across more than an octave of optical wavelengths, thanks to the substantially relaxed birefringence limit and broadband compatibility of X-cut TFLT (Fig. \ref{fig:fig1}(e)).

Figures \ref{fig:fig3}(c) and \ref{fig:fig3}(d) show representative comb spectra in the near-visible and near-infrared, generated with a 30 GHz RF drive amplified to deliver 28.84 dBm of RF power on-chip. The fitted modulation depths for the two wavelengths are 4.19$\pi$  and 2.88$\pi$, respectively, corresponding to $V_\pi$ values of 2.09 V and 3.04 V, in agreement with the calibrated values in Fig. \ref{fig:fig3}(b). The combs contain 37 and 31 lines, spanning 2.1 and 3.4 nm around 765 and 1060 nm, respectively. The $V_\pi$ values extracted at high RF power match those found from low-power driving (Fig. \ref{fig:fig3}(b)), indicating that the waveguide-based EOC features consistent performance across drive levels. Further, the generated spectra are in excellent agreement with expected Bessel function distributions (see Supplementary Information \ref{bessel}), in contrast with prior demonstrations on X-cut TFLN \cite{renaud2023sub}, consistent with phase modulation without appreciable polarization-hybridization-induced distortion under these measurement conditions.

\section{Broadband near-visible and near-IR resonator-based EOCs}
\begin{figure*}[t]
\centering
\includegraphics[width= 0.6 \linewidth]{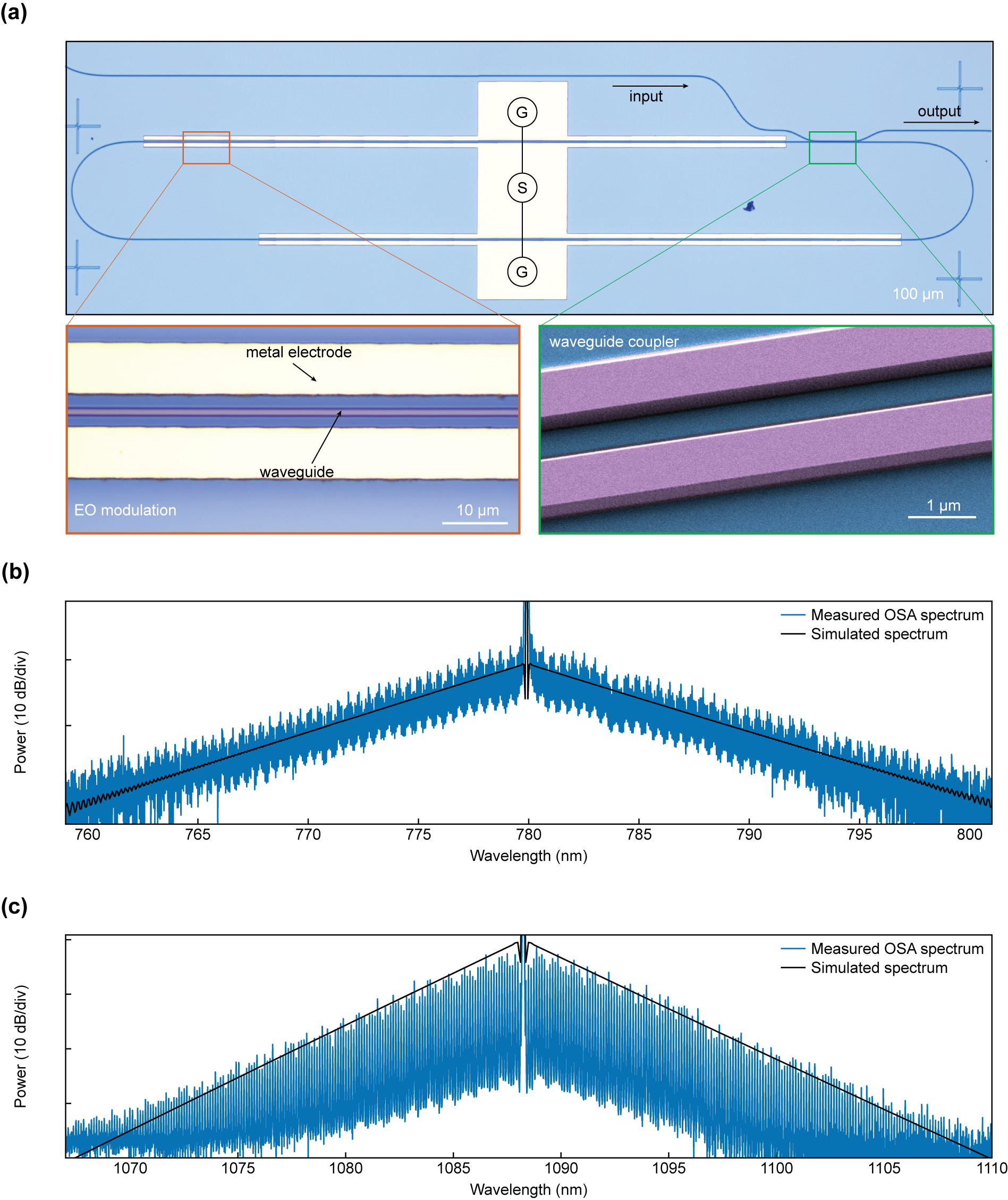} 
\caption{\textbf{Broadband X-cut TFLT resonator-based EOCs at shorter-than-telecom wavelengths.}
\label{fig:fig4}
\textbf{(a)} Image of a representative resonator-based EOC generator. Light is coupled into and out of the racetrack resonator through a single bus waveguide, and the racetrack is modulated by capacitive electrodes in push-pull configuration (the ground-signal-ground electrode configuration is labeled GSG). The orange box shows a zoomed-in microscope image of the modulation section (electrode-to-waveguide edge gap is 2.0 $\mu$m), and the green box shows a false-colored scanning electron microscope (SEM) image of the coupling region. The TFLT waveguide rib (slab) is shown in purple (blue). \textbf{(b, c)} Optical spectra of resonator-based EOCs generated in devices designed for 780 nm (b) and 1060 nm (c), with pump wavelengths near 780 and 1088 nm, respectively. The vertical axes are truncated to omit the strong pump line.  In (b), the resonator free spectral range (FSR) is 30.495 GHz, the pumped resonance has a loaded Q of $1.77 \cdot 10^6 $ ($Q_i$ = $2.89 \cdot 10^6$ , $Q_e = 4.59\cdot10^6$ ), and the device is driven at a modulation depth  $\beta \sim 0.98 \pi$. In (c), the resonator FSR is 31.3318 GHz, the pumped resonance has a loaded Q of $0.4 \cdot 10^6$  ($Q_i = 2.07 \cdot10^6$  and $Q_e = 0.49\cdot 10^6 $), and the device is driven at a modulation depth $\beta \sim 0.88 \pi$. The simulated envelopes based on Q-factor and modulation depth calibrations are overlaid as black lines, consistent with the measured spectra. 
 }
\end{figure*}

By combining low-loss resonators with efficient electro-optic modulation, we demonstrate resonator-based TFLT EOCs in devices designed for operation near 780 and 1060 nm, pumped near 780 and 1088 nm, respectively. In resonator-based EOCs, driving at a modulation frequency close to the resonator FSR resonantly enhances EO sideband generation through repeated interactions between the optical and microwave fields. Low optical losses and mode-hybridization-free integrated dispersion profiles across a broad bandwidth (Fig. \ref{fig:fig2}) are therefore essential for the cascaded sideband generation process to extend across many resonator modes and form a broad frequency comb.

Figure \ref{fig:fig4}(a) shows images of a representative device, which consists of a racetrack resonator patterned with a lumped-element electrode in push-pull configuration, along both straight sections of the racetrack \cite{zhang2019broadband, hu2022high}.  We calibrated the $V_\pi$ of both sets of electrodes by fitting comb slopes at low RF powers (see Supplementary Information \ref{methods}), obtaining 17.0 and 22.73 V for the 780 nm and 1060 nm devices, respectively.

Next, we use an RF power amplifier to drive the 780 and 1060 nm devices, with on-chip microwave powers of 34.43 dBm and 35.98 dBm at 30.495 and 31.3318 GHz, respectively. The experimentally measured comb spectra are shown in Fig. \ref{fig:fig4}(b) and \ref{fig:fig4}(c). The combs span approximately 40 nm, corresponding to $\sim$19 THz ($\sim$630 lines) centered about 780 nm and $\sim$10 THz ($\sim$330 lines) centered about 1088 nm. The simulated comb envelopes overlaid in Fig. \ref{fig:fig4}(b) and \ref{fig:fig4}(c) use the calibrated parameters $Q_L$, $V_\pi$, and applied RF power and are consistent with the measurements. The 780 nm resonator-based EOC spans $\sim$19 THz at a directly detectable 30.495 GHz line spacing, about four times the span of state-of-the-art planar Kerr microcombs at comparable spacings in this band (see Supplementary Information \ref{benchmark}).

The measured comb shapes are close to the theoretical ideal (see Supplementary Information \ref{reoc}). In particular, the envelopes are symmetric about the pump, decrease linearly in power (on a logarithmic scale) with increasing absolute mode number, and exhibit no sharp cutoff or dips across their full spans. Note that a mode crossing within the comb bandwidth can shift a resonance away from the nominal frequency grid and truncate or distort the comb profile at that frequency location. The smooth comb envelopes show no resolved signatures of strong mode-crossing perturbations over the observed comb spans, consistent with the simulations in Fig. \ref{fig:fig1}.

\section{Discussion}
In summary, we demonstrated an X-cut TFLT platform that combines low intrinsic loss, mode-crossing-free operation, and efficient EO modulation for broadband EOC generation at shorter-than-telecom wavelengths. Stand-alone resonators fabricated on 400- and 500-nm-thick films reach mean intrinsic quality factors of $4.39  \cdot  10^6$ and $2.72  \cdot  10^6$ near 780 and 1060 nm, respectively. We experimentally verified that electro-optic efficiency scales approximately inversely with wavelength in a single waveguide-based EOC operated across more than an octave of pump wavelengths, and we generated resonator-based EOCs spanning approximately 40 nm at pump wavelengths near 780 and 1088 nm, with electronically detectable line spacings of approximately 30 GHz.  With appropriate stabilization and integration, these sources could support microwave repetition-rate division in hybrid Kerr–EO systems \cite{song2025hybrid}, broadband optical metrology \cite{moille2026self}, Rubidium-referenced integrated wavemeters \cite{niu2023integrated}. 

Several developments could improve our results. Since the resonator-based EOC spectra show no group-velocity dispersion-induced cutoffs above the measurement floor, the present spans are still limited by the intrinsic loss and modulation depth, both of which can be improved. Intrinsic loss can be reduced through further fabrication optimization such as wavelength-specific low-loss cladding development and sidewall roughness mitigation \cite{He2025LT}. Modulation depth can be increased by further reducing the electrode gaps since our current designs are not yet at the metal-absorption limit. At even shorter wavelengths, the large, normal group-velocity dispersion becomes the limiting factor on resonator-based EOC span \cite{buscaino2020design,song2026universal}, and extending such combs further down into the visible light regime will require dispersion engineering, for which the large range of permissible film thicknesses of X-cut TFLT provides a valuable design space (see Supplementary Information \ref{dispersion}). 

In addition to waveguide- and resonator-based EOCs, the demonstrated $V_\pi$  scaling with wavelength has broad implications. This favorable scaling benefits any device where strong EO coupling is essential, including opto-electronic oscillators \cite{yao1996optoelectronic,ma2024ka}, microwave photonics \cite{torres2014optical}, quantum transducers \cite{xu2021bidirectional, holzgrafe2020cavity}, and topological physics simulators \cite{yuan2018synthetic, dutt2020single}. Transitioning these devices to wavelengths below the telecom band could improve their energy efficiency and overall performance, and X-cut TFLT provides a versatile platform for developing these directions.

\vspace*{12 pt}
\section*{Acknowledgements}
We thank Kartik Srinivasan, Grégory Moille, Emmanuel Bourgon, Alekhya Ghosh, Shao-Chien Ou (UMD), and Scott Diddams (CU Boulder) for helpful discussions on EOCs. We thank Benjamin Vakoc (MGH) for loaning equipment. The devices were fabricated in the Harvard Center for Nanoscale Systems, a member of the National Nanotechnology Coordinated Infrastructure Network (NNCI), which is supported by the National Science Foundation under NSF award no. ECCS-2025158.

\section*{Funding}
This work was supported by Vector Atomic (VAS-25-0002),  MagiQ Technologies, Photonic Systems Inc., Korea Advanced Institute of Science and Technology, 1AU Technologies Inc. (A59560), Amazon Web Services (A60290), Gordon and Betty Moore Foundation (13895), Massachusetts General Hospital (GR1000125-S01, GR1006102-S01), and Physical Sciences Inc. (SC 10-42193-140304). A.C. acknowledges support from the Rubicon postdoctoral fellowship from the Dutch Research Council (019.231EN.011; Grant ID: \url{https://doi.org/10.61686/MOMOT87621}). H.H. acknowledges support from RS-2022-NR068818, RS-2025-25464616, and 2021M3H3A1036573. 

\section*{Competing interests}
M.L. is involved in developing lithium niobate technologies at HyperLight Corporation. The authors declare no other competing interests.

\section*{Data availability}
All data needed to evaluate the conclusions in the paper are present in the paper and/or the Supplementary Information. Raw data will be made publicly available upon publication.


\bibliography{references_final}

\clearpage
\onecolumngrid
\appendix
\setcounter{figure}{0}
\setcounter{table}{0}
\setcounter{equation}{0}
\renewcommand{\thefigure}{S\arabic{figure}}
\renewcommand{\thetable}{S\arabic{table}}
\renewcommand{\theequation}{S\arabic{equation}}
\renewcommand{\thesection}{S\arabic{section}}
\begin{center}{\large\bfseries Supplementary Information}\end{center}

\section{Methods}
\label{methods}
\subsection{Device design} The 780 nm resonator uses a 0.7 $\mu$m wide waveguide with a 266 nm rib and 147 nm slab, a 4.7 $\mu$m electrode gap, and a directional coupler to the bus waveguide. The 1060 nm resonator uses a 285 nm rib and 205 nm slab with a 5.4 $\mu$m electrode gap. The 1060 nm resonator measured for Fig. \ref{fig:fig2} has a waveguide width of 0.9 $\mu$m. The 1060 nm resonator used for comb generation has a waveguide width of 0.9 $\mu$m at the coupler section and tapers to 1.4 $\mu$m to reduce sidewall scattering loss. 

\begin{figure}[h!]
\centering
\includegraphics[width= 0.9 \linewidth]{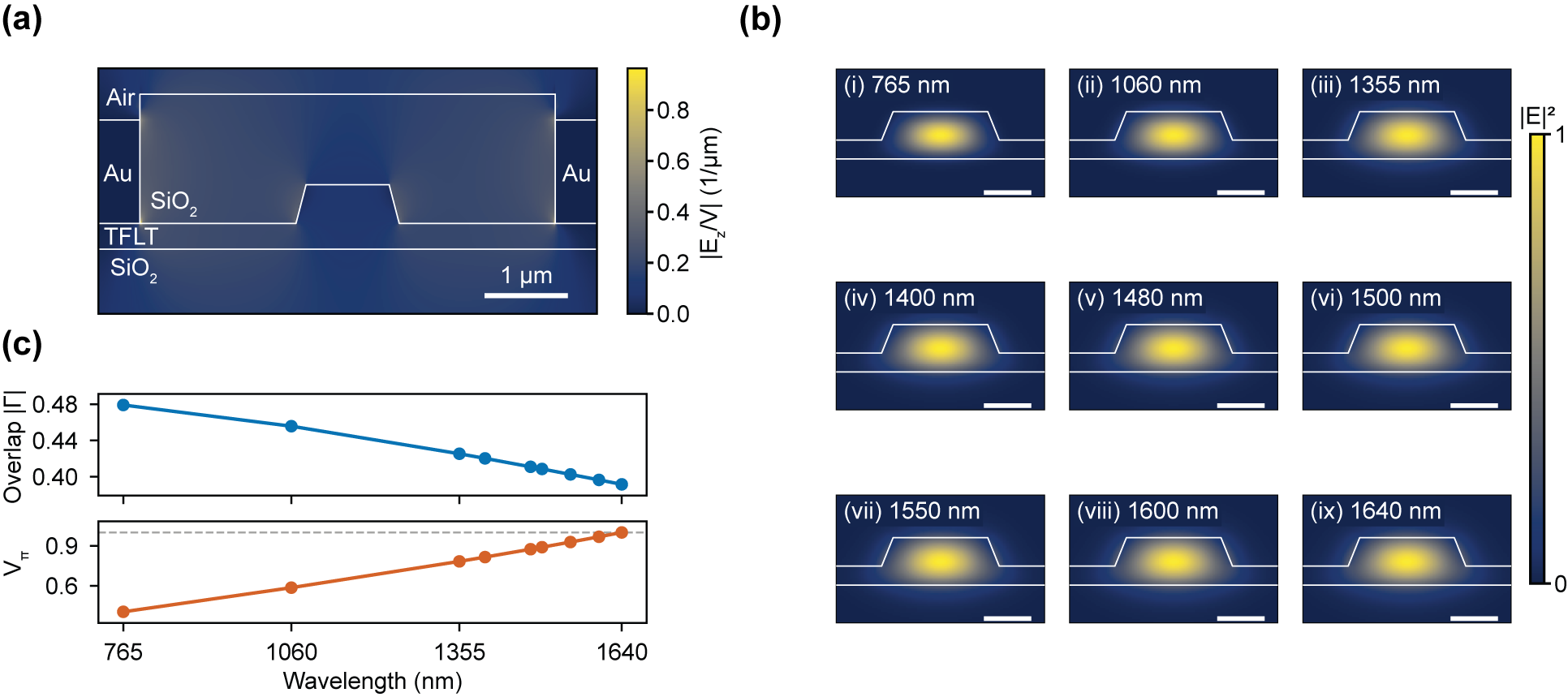} 
\caption{\textbf{Simulated EO efficiency across an octave.}
\label{fig:figS1}
\textbf{(a)} Schematic cross-section of the TFLT phase modulator, showing the simulated in-plane RF field $|E_z/V|$ normalized to the applied voltage, for an X-cut TFLT rib waveguide with top oxide cladding between gold electrodes. The waveguide is 1 $\mu$m wide, with a 244 nm rib, 255 nm slab, 68$^\circ$ sidewall angle, 1 $\mu$m top cladding, and an electrode gap of 5 $\mu$m. Au: gold, SiO2: silicon dioxide; TFLT: thin-film lithium tantalate. \textbf{(b)} Simulated fundamental TE mode intensity profiles $|E|^2$ (normalized) at pump wavelengths from (i) 765 nm to (ix) 1640 nm, spanning the wavelengths used in the waveguide-based EOC measurements. Scale bars: 500 nm. \textbf{(c)} Top: EO overlap $\Gamma$ between the RF field in (a) and the optical field in (b) as a function of wavelength. As the wavelength increases, the optical $|E|^2$ confinement inside the TFLT waveguide decreases; therefore the overlap between the RF and the optical field decreases as a function of wavelength. Bottom: Simulated $V_\pi$ for the geometry in (a), normalized to its value at 1640 nm (dashed line). The simulated  $V_\pi$  increases approximately linearly with $\lambda$, in agreement with the experimental data in Fig. \ref{fig:fig3}.}
\end{figure}

The waveguide-based EOC uses a 1.0 $\mu$m wide waveguide with a 244 nm rib and 255 nm slab, a 5 $\mu$m electrode gap, and a 2 cm long interaction region with the co-propagating microwave field. The signal-electrode width is designed to be 30 $\mu$m. The simulated in-plane RF field can be seen in Fig. \ref{fig:figS1}(a), and the optical mode confinement for the measured wavelengths (765, 1060, 1355, 1400, 1480, 1500, 1550, 1600, and 1640 nm) can be seen in Fig. \ref{fig:figS1}(b).

\subsection{Device fabrication} The phase modulator and resonant comb devices were fabricated on commercially available X-cut TFLT wafers purchased from NANOLN. The initial TFLT film thicknesses are approximately 400 and 500 nm, on top of a 7.0 and 4.5 $\mu$m thermal oxide and a 0.525 mm silicon carrier substrate, respectively. The difference in buried oxide thickness is due to wafer availability. The optical layer was defined using electron beam lithography (EBL) with hydrogen silsesquioxane (HSQ) resist and transferred into the TFLT layer by ion-beam etching. Etch redeposition was subsequently removed using a 70$^\circ$C $\text{KOH:H}_2\text{O}_2$ wet treatment. Dilute hydrofluoric acid (HF) was used to strip the remaining resist. The chips were annealed on a 500$^\circ$C hot plate for more than 12 hours. For all devices,  a 1 $\mu$m $\text{SiO}_2$ top cladding was deposited using inductively coupled plasma chemical vapor deposition, followed by a 2 h anneal at 520$^\circ$C in an oxygen-rich environment. Electrodes were patterned using a metallization lift-off process that involves either EBL or photolithography to define the electrodes, etching away the $\text{SiO}_2$ cladding down to the TFLT slab, and thermal evaporation of a titanium-gold bilayer on top of the slab. The gold thickness is 400 nm for the resonator comb devices and 850 nm for the phase modulator devices. Metal lift-off was performed using Remover PG. Waveguide facets were formed through dicing and mechanical polishing. 

\subsection{Optical and RF measurements} The laser light (New Focus Velocity TLB-6700; Toptica CTL 1050; Santec TSL-570; and Santec TSL-510) was coupled into and out of the bus waveguide facets with lensed fibers, with polarization set to TE using a fiber polarization controller. All comb measurements were performed at room temperature. The RF field is generated using a signal generator (Keysight E8257D), and amplified using an RF amplifier (RF-Lambda RFLUPA27G34GN) when used for high-power measurements. The RF signal is applied using a pair of ground-signal-ground (GSG) probes (GGB 40A-GSG). The modulated output signal was split with a 99/1 coupler, where 1 percent is directed to a power meter for monitoring coupling, and the remaining 99 percent is sent to the OSA (Yokogawa AQ6373E, Yokogawa AQ6370D). For resonant combs, the modulation frequency was set to match the resonator FSR, and optical detuning was optimized by tuning the piezo motor of the laser.

\subsection{$V_\pi$ calibration for waveguide-based EOC} On-chip RF power was calibrated by measuring and subtracting the loss of the RF cables and probes at each modulation frequency. For the phase modulator, the comb line powers were extracted from the OSA spectrum by peak finding and the n-th sideband powers were fitted to  $|J_n(\beta)|^2$ (see Supplementary Information \ref{bessel}), where $J_n$ is the $n$-th order Bessel function of the first kind. The fit used the \texttt{lmfit} package, with $\beta$ and an overall scaling as free parameters. The half-wave voltage was then obtained from the equation $V_\pi = \pi V_p/\beta$, where $V_p$ is the applied voltage given by $V_p =\sqrt{2P_{RF}Z_0}$  for on-chip $P_{RF}$ and $Z_0 = 50 \,\Omega$.

\subsection{$V_\pi$ calibration for resonator-based EOC}  For a resonator-enhanced EOC driven at the FSR, the comb-line power $P_p$  decays exponentially with mode number $p$ away from the pump (see Supplementary Information \ref{reoc}), $P_p \propto \exp(-|p|\kappa T/\beta )$, where $\kappa = \omega_0/Q_L$ is the loaded energy decay rate at the pump frequency $\omega_0$, $T$ is the round-trip time, and  $\beta$ is the modulation depth. We assigned mode numbers relative to the pump ($p = 0$) and fit a line to the comb-line powers (in dB) versus $p$, on both the red and blue sides of the pump, using \texttt{scipy.optimize.curve\_fit}. Converting the fitted slope to natural-log units, $|s|$, gives $\beta = \kappa T/|s|$. With the measured $Q_L$, FSR, calibrated on-chip drive voltage $V_p$, and the fitted slope, the $V_\pi$ value can be obtained.

\section{Stability of TFLT comb devices}

\begin{figure}
\centering
\includegraphics[width= 0.9 \linewidth]{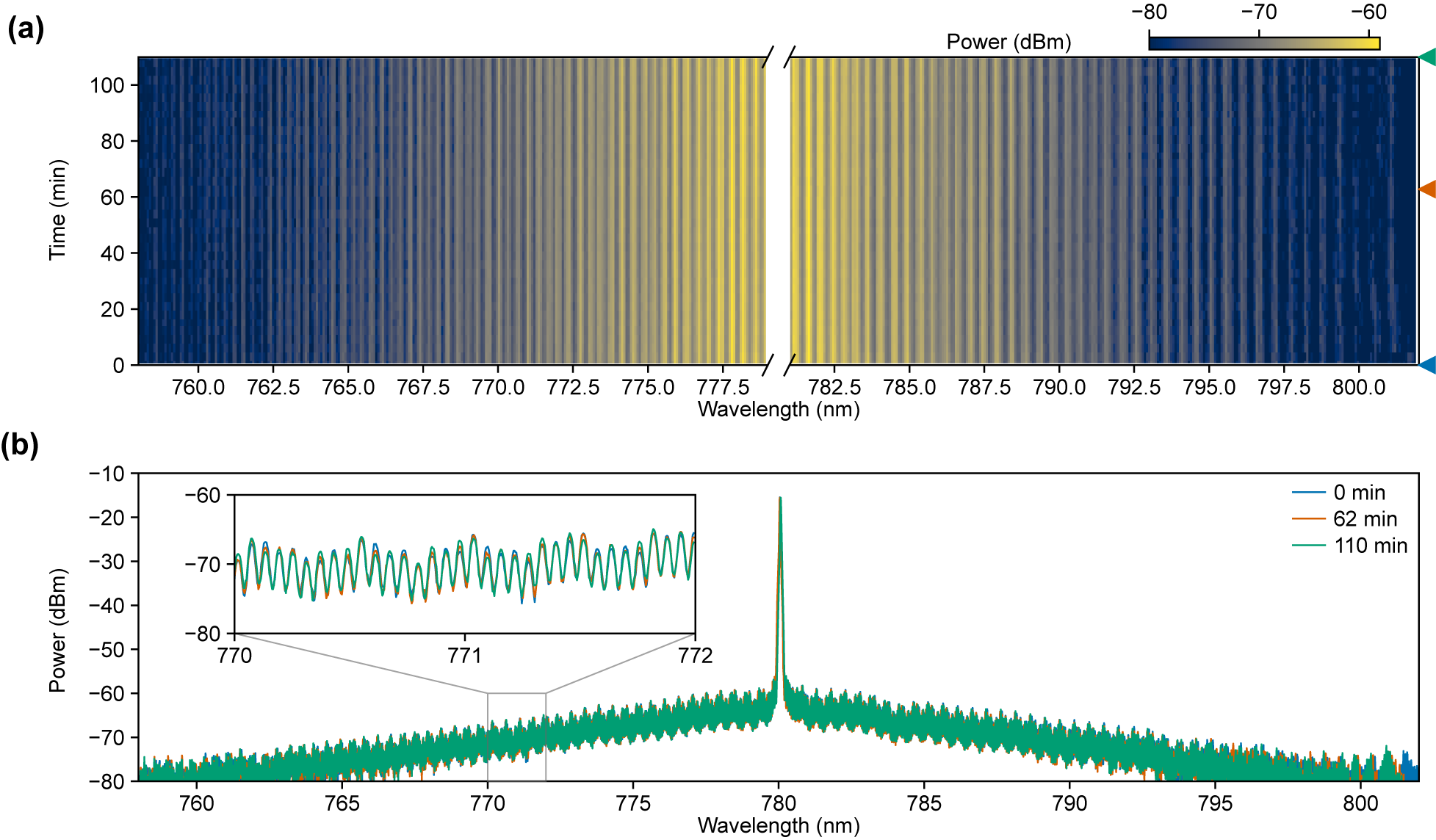} 
\caption{\textbf{Free-running stability of the resonator-based EOC.}
\label{fig:figS2}
\textbf{(a)} Mode-by-mode optical power plotted in wavelength and time over 110 min, consisting of spectra recorded every 3 min. The 779-781 nm region around the pump is omitted for clarity of visualization, and the upper limit of the color bar is capped at -59 dBm to show the weaker comb lines in both wings. The triangles on the right axis mark the times at which three independent spectra (shown in (b)) were collected. Across the full measurement duration, the comb lines remain fixed in wavelength and exhibit no substantial change in comb line power. Throughout the measurement, there was no active feedback applied to the laser, the RF drive, or the input/output coupling. \textbf{(b)} Overlaid optical spectra recorded at 0, 62, and 110 min under continuous operation, with an RF drive frequency of 30.497 GHz and a pump wavelength of 780 nm. The inset shows a zoom-in of the spectra between 770 and 772 nm.} 
\end{figure}

Assessing the stability of resonator-based devices under near-visible wavelength pumping is particularly important given the rarity of steady-state measurements in the literature. We assessed the temporal stability of the comb generated by the $\sim780$ nm device by measuring optical spectra approximately every 3 min for over 110 min. The time evolution of the comb spectrum over 110 minutes is shown in Fig. \ref{fig:figS2}(a). Representative spectra at approximately 0, 62, and 110 min are overlaid in Fig.  \ref{fig:figS2}(b). The consistency in comb envelope and shape indicates that the resonator-based EOC is stable over the measurement period. The drift at the comb edge is likely due to fluctuations in laser wavelength or in the input/output coupling condition from lensed fibers to the chip.

\section{Dispersion engineering enabled by thicker TFLT films }
\label{dispersion}
\begin{figure}
\centering
\includegraphics[width= 0.9 \linewidth]{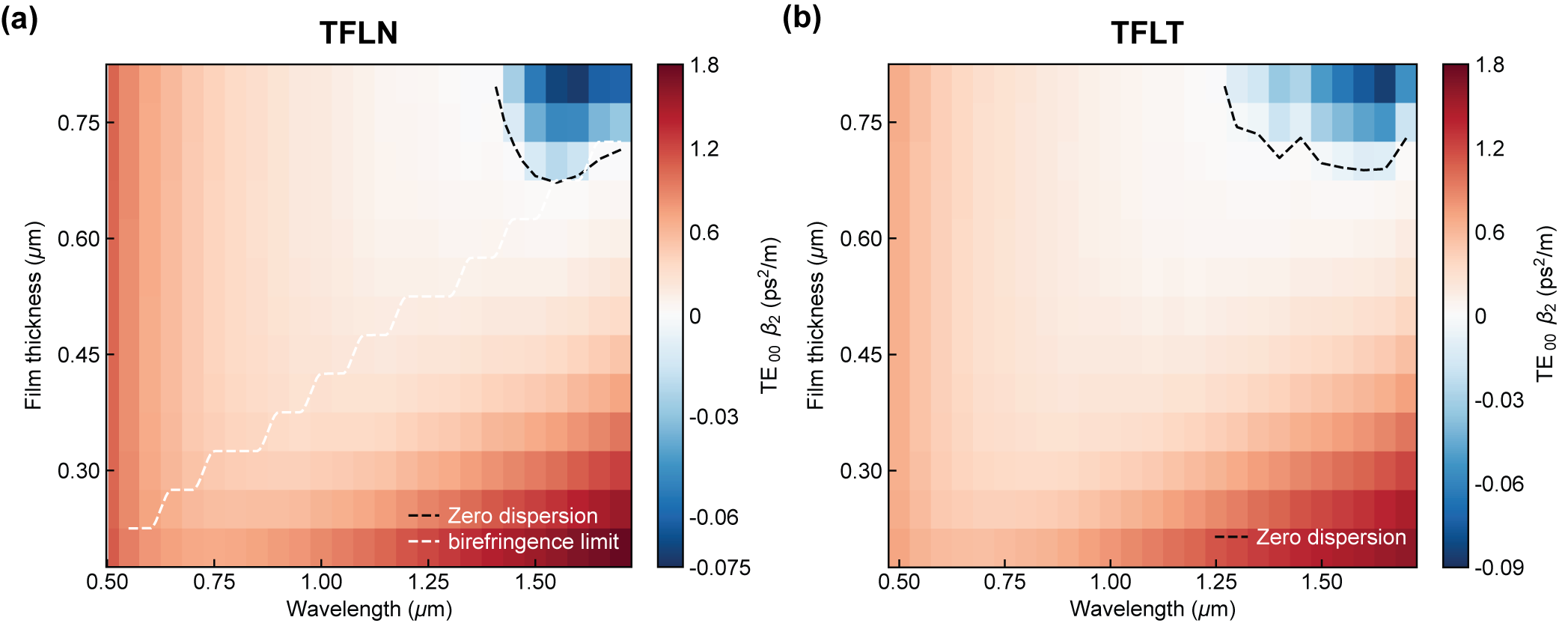} 
\caption{\textbf{Group-velocity dispersion of the fundamental TE mode in TFLN and TFLT waveguides.}
\label{fig:figS3}
Simulated GVD parameter $\beta_2$ of the TE$_{00}$ mode as a function of wavelength and film thickness for TFLN (a) and TFLT (b) rib waveguides. Red shows normal dispersion ($\beta_2 > 0 $) and blue shows anomalous dispersion ($\beta_2 < 0 $). The color scale is asymmetric so that the small anomalous values can be seen. Black dashed lines mark zero dispersion ($\beta_2 = 0$). The white dashed line in (a) marks the birefringence limit; above it, the fundamental TE and TM modes can hybridize. No corresponding boundary appears for TFLT within the simulated parameter range, and therefore the design space for dispersion is broader.} 
\end{figure}

Dispersion engineering is central to nonlinear integrated photonics. For our purposes, dispersion determines the maximum bandwidth of the resonant EOCs. Beyond EOCs, dispersion plays a role in the existence regime of dissipative Kerr solitons \cite{kippenberg2018dissipative}, phase-matching in difference frequency generation \cite{mishra2022ultra}, gain bandwidth of optical parametric amplification \cite{kuznetsov2026all}, and other nonlinear processes. Material dispersion is intrinsic to the thin-film platform, but changing the waveguide geometry modifies modal confinement and can tune the $n_{eff}$ of the guided mode, and therefore the total group-velocity dispersion (GVD) of the fundamental TE mode. Access to thicker films widens the range of dispersion that can be reached. In Fig. \ref{fig:figS3}, we simulate the GVD parameter $\beta_2$ of the TE$_{00}$ mode as a function of film thickness (0.2–0.8 $\mu$m) and wavelength (0.5–1.7 $\mu$m) for TFLN (a) and TFLT (b) rib waveguides with top width equal to the vacuum wavelength, etch depth equal to half of the film thickness, 68$^{\circ}$ sidewall angle, and 1 $\mu$m of top oxide (same parameters as Fig. \ref{fig:fig1}). 

Both TFLN and TFLT platforms show strong normal dispersion at short wavelengths and in thin films. As the film thickness increases,  $\beta_2$ decreases due to the greater optical mode confinement. Anomalous dispersion ($\beta_2 < 0$) then appears in the telecom band once the film is thicker than about 0.65 $\mu$m. As shown in Fig. \ref{fig:fig1}, the usable design space of TFLN is limited by the material's large birefringence, marked by the white dashed line. This leaves a narrow window where the TE$_{00}$ mode is free of hybridization and anomalously dispersive or close to zero dispersion. Towards shorter wavelengths, TFLN is restricted to thin films with strongly normal dispersion. Without the birefringence constraint, TFLT therefore offers a larger and less constrained dispersion design space. Note that this simulation does not span the full range of achievable dispersion values. More waveguide engineering, for example, changing the waveguide width and etching depth, can tune the geometric contribution further.

\section{Bessel expansion of harmonic phase modulation}
\label{bessel}

For a phase modulator, consider an optical field with carrier frequency $\omega_0$ and amplitude $A_0$, co-propagating with an RF drive $V(t) =V_p\sin(\omega_m t)$, where $V_p$ is the applied voltage amplitude. The field accumulates an additional phase $\Delta\phi = \pi V(t) / V_\pi = \beta \sin (\omega_mt)$,  where $V_\pi $ is the half-wave voltage, and $\beta= \pi V_p/V_\pi$ is the modulation depth. The modulator output is therefore $A(t) = A_0 e^{i\omega_0 t}e^{i\beta\sin(\omega_mt)}$. Using the Jacobi-Anger expansion,  the output then becomes $A(t) = A_0 \sum_{n=-\infty}^{\infty}{J_n(\beta) e^{i(\omega_0 + n \omega_m)t }}$ in the time domain, and its Fourier transform is $\hat{A}(\omega) = 2 \pi A_0 \sum_{n=-\infty}^{\infty} J_n(\beta)\delta(\omega - \omega_0 - n \omega_m)$ in the frequency domain.  The frequency domain therefore consists of comb lines at $\omega_0 \pm n\omega_m$, and the optical power in the $n$-th line is proportional to $|J_n(\beta)|^2$. Since $J_{-n}(\beta)=(-1)^nJ_n(\beta)$, the ideal EOC spectrum is symmetric about the pump frequency. We fitted the measured comb line powers to $|J_n(\beta)|^2$ in Fig. \ref{fig:fig3} to extract the corresponding $\beta$ values. 

\section{Resonator EOC ideal comb shape}
\label{reoc}

We follow the EOC model in Ref.~\cite{buscaino2020design}. A continuous-wave input field, $E_{in}(t) = E_{in} e^{i\omega_0 t}$, couples into a resonator with round-trip time $T$, through a coupler with power coupling coefficient $k$. The racetrack has a round-trip power loss $1-\alpha$, and the intracavity phase modulation is $\beta\sin(\omega_m t)$, where $\omega_m$ is the microwave angular frequency and $\beta = \pi V_p/V_\pi$ is the modulation depth.

Let $E_n(t)$ be the intracavity field after the modulator on the $n$-th round trip. Over one round trip, the field propagates around the racetrack, is combined with the newly injected pump, and passes the modulator again:
\begin{equation}
  E_{n+1}(t) = \sqrt{\alpha}\, e^{i\beta\sin(\omega_m t)}
  \left[ \sqrt{1-k}\, E_n(t-T) + i\sqrt{k}\, E_{\mathrm{in}}(t) \right].
  \label{eq:roundtrip}
\end{equation}
The corresponding through-port field that is coupled back into the bus waveguide is
\begin{equation}
  E_{\mathrm{out}}(t) = \sqrt{1-k}\, E_{\mathrm{in}}(t) + i\sqrt{k}\, E_c(t),
  \label{eq:output}
\end{equation}
where $E_c(t)$ is the steady-state intracavity field. We define the round-trip field
retention as $r = \sqrt{\alpha(1-k)}$, so that
$1 - r^2 \approx \kappa T = \omega_0 T / Q_L $ is the fractional round-trip power loss.
First, consider a dispersionless resonator with the pump on resonance and the microwave frequency matched to the FSR. Successive round trips then accumulate the same modulation phase. Starting from an empty cavity and taking the steady-state limit returns
\begin{equation}
  E_c(t) = i\sqrt{\frac{k}{1-k}}\, E_{in} e^{i\omega_0 t}
  \sum_{m=1}^{\infty} r^m e^{i m\beta \sin(\omega_m t)}.
  \label{eq:steadystate}
\end{equation}
The $m$-th term represents light that has made $m$ passes through the modulator: it is attenuated by $r^m$ and carries the accumulated phase $m\beta\sin\omega_m t$.
Substituting Eq.~\eqref{eq:steadystate} into Eq.~\eqref{eq:output} and applying the Jacobi--Anger expansion, $e^{i m\beta\sin\omega_m t} = \sum_p J_p(m\beta)\, e^{i p\omega_m t}$, the power in the $p$-th output comb line is: 
\begin{equation}
  P_p = (1-k)\, P_{\mathrm{in}}
  \left| \delta_{p0} - \frac{k}{1-k} \sum_{m=1}^{\infty} r^m J_p(\beta m) \right|^2,
  \label{eq:combpower}
\end{equation}
where $P_{\mathrm{in}} = |E_{in}|^2$, $J_p$ is the Bessel function of the first kind, and $\delta_{p0}$ is the Kronecker delta. Equation~\eqref{eq:combpower} expresses each
comb-line amplitude as a coherent sum over paths with different numbers of round trips. For a given order $p$, the Bessel coefficient $J_p(m\beta)$ becomes appreciable primarily when $m\beta \gtrsim |p|$. Higher-order lines therefore rely increasingly on light that has undergone more round trips (higher $m$), and this light experiences greater attenuation (attenuation scales as $r^m$). The sideband powers can be approximated as
\begin{equation}
  P_p \propto \exp\!\left( -\frac{|p|\,(1-r^2)}{\beta} \right), \qquad p \neq 0,
  \label{eq:envelope}
\end{equation}
which is a symmetric triangle on the dB scale. Increasing $\beta$ or reducing the round-trip loss consequently broadens the comb and reduces its envelope slope. This is the basis of the $V_\pi$ calibration for resonant EOC in Supplementary Information \ref{methods}.

Dispersion modifies this ideal envelope by making the cold-cavity resonances unequally spaced, while the generated comb frequencies remain on the equally spaced grid $\omega_0 + p\omega_m$. We write the cold-cavity resonance frequencies as
\begin{equation}
  \omega_p = \omega_c + p D_1 + D_{int}(p),
  \label{eq:dint}
\end{equation}
where $\omega_c$ is the resonance near the pump, $D_1 = 2\pi/T$, and $D_{int}(p)$ is the integrated dispersion. Defining the pump detuning as
$\Delta\omega_0 = \omega_0 - \omega_c$ and the microwave mismatch as
$\Delta\omega_m = \omega_m - D_1$, the round-trip phase mismatch of comb line $p$ from its corresponding cavity resonance is
\begin{equation}
  \theta_p = \Delta\omega_0 T + p\,\Delta\omega_m T + \frac{\beta_2 L}{2}\,(p\omega_m)^2,
  \label{eq:phasemismatch}
\end{equation}
where $\beta_2$ is the group-velocity dispersion and $L$ is the round-trip length. Optical detuning, microwave mismatch, and second-order dispersion therefore contribute constant, linear, and quadratic terms in comb line $p$, respectively.

These phase mismatches change the interference between successive modulation pathways. As the mismatch increases, the spectrum deviates from its ideal exponential envelope and can develop a steeper roll-off or bandwidth limit. In the round-trip phase approximation, the tolerable phase detuning is associated with
\begin{equation}
  |\theta_p| \lesssim \beta.
  \label{eq:tolerance}
\end{equation}
This condition estimates the accessible spectral range. Pure quadratic dispersion with resonant optical and microwave excitation preserves symmetry between positive and negative comb orders. Microwave mismatch introduces a term odd in $p$, which, when combined with quadratic dispersion, can produce different slopes and spans on the two sides of the pump.

To calculate the spectrum including coherent interference, we expand the
intracavity field as
\begin{equation}
  E_c(t) = \sum_{p=-\infty}^{\infty} E_p\, e^{i(\omega_0 + p\omega_m)t}.
  \label{eq:expansion}
\end{equation}
The steady-state amplitudes are
\begin{equation}
  E_p = r \sum_{q=-\infty}^{\infty} J_q(\beta)\, E_{p-q}\, e^{i\theta_{p-q}}
  + i\sqrt{\frac{k}{1-k}}\, r\, E_{in} J_p(\beta)\, e^{i\theta_{0}}.
  \label{eq:linearsystem}
\end{equation}
Similar to the previous derivation, the first term describes propagation of the existing intracavity field followed by modulation from order $p-q$ into order $p$, and the second term describes the newly injected pump after propagation and modulation. This linear system can be solved numerically, and the output comb amplitudes follow from Eq.~\eqref{eq:output}.

An avoided crossing between the fundamental quasi-TE and TM modes introduces a localized perturbation to the resonance frequencies, adding a localized phase $\delta\theta_{p_x}$ to line $p_x$, and hence to $D_{int}(p)$. A weak perturbation ($|\delta\theta_{p_x}| \ll \beta$) can cause dips in the envelope and weak spectral ripples. A sufficiently strong perturbation (if $\delta\theta_{p_x}$ pushes $\theta_{p_x}$ outside of $(-\beta, \beta)$) can terminate frequency conversion
across the affected region and act as a partial reflector in the synthetic frequency dimension~\cite{hu2022mirror,dutt2022creating}. Moreover, mode hybridization can modify linewidths, bus coupling, and EO coupling strengths in addition to shifting resonance frequencies. The large birefringence of X-cut TFLN places TE--TM crossings within the comb bandwidth at short wavelengths, whereas the low birefringence of X-cut TFLT removes this constraint.

\section{Frequency dependence of the half-wave voltage $V_\pi$}

\begin{figure}
\centering
\includegraphics[width= 0.5 \linewidth]{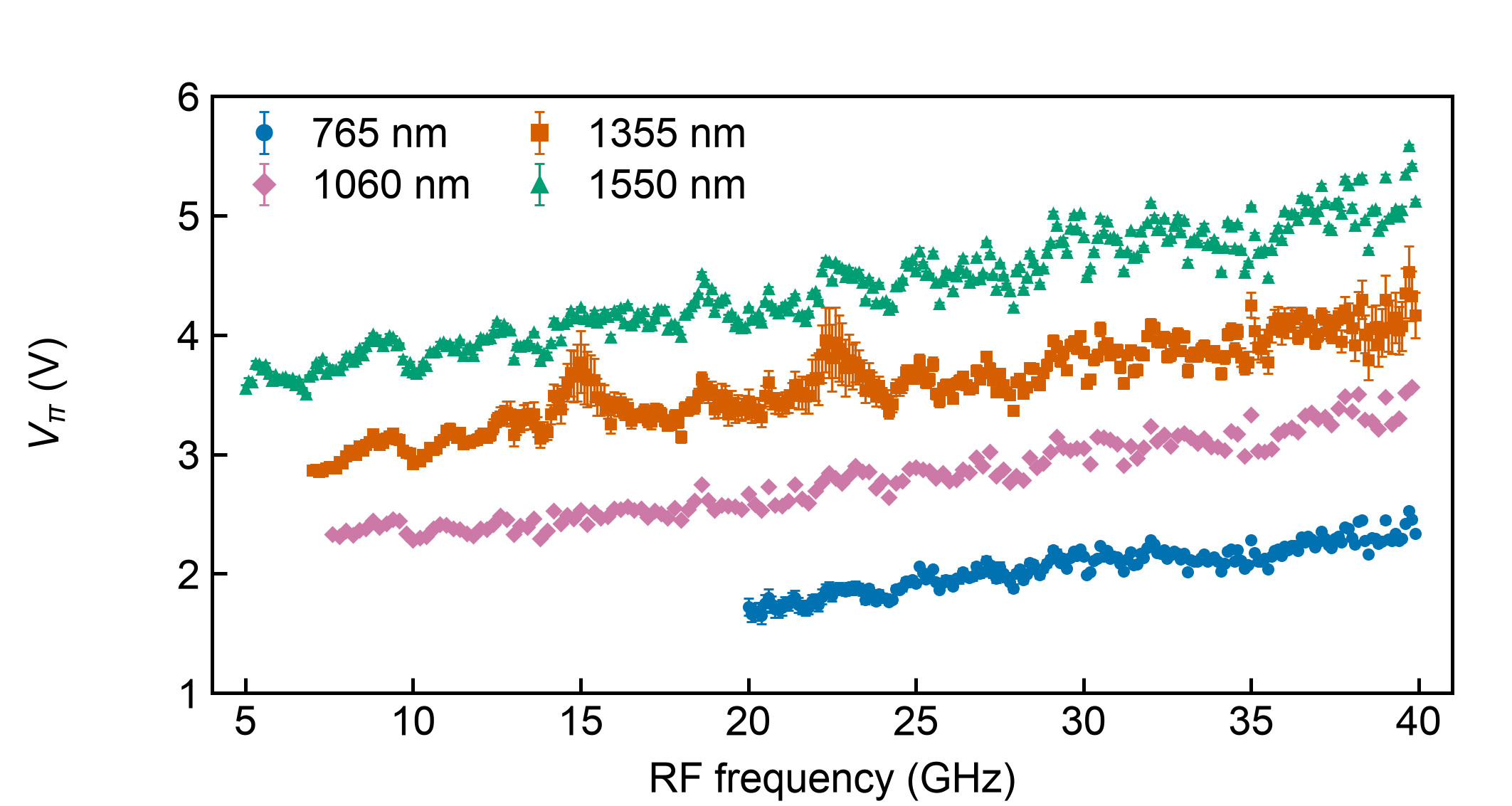} 
\caption{\textbf{Frequency dependence of $V_\pi$.}
\label{fig:figS4}
 $V_\pi$ of the phase modulator from Fig. \ref{fig:fig3}, measured at RF frequencies from 5 to 40 GHz at 765, 1060, 1355 and 1550 nm. Due to the limited resolution of the OSA, sidebands at lower modulation frequencies cannot be resolved precisely, so only data where the sidebands are well resolved are shown. $V_\pi$ increases with RF frequency at every wavelength. We attribute this to increasing electrode RF loss, impedance mismatch, and RF–optical velocity mismatch.  At any given frequency, $V_\pi$ is lower at shorter wavelengths, as shown previously in Fig. \ref{fig:fig3}. 
}
\end{figure}

To complement the wavelength-scaling measurements in Fig. \ref{fig:fig3}, we characterized $V_\pi$ of the same 2 cm long X-cut TFLT phase modulator as a function of RF drive frequency from 5 to 39.9 GHz, in 0.1 GHz steps, at pump wavelengths of 765, 1060, 1355 and 1550 nm (Fig. \ref{fig:figS4}). At each frequency, $V_\pi$ was extracted by fitting the generated sideband powers to $|J_n(\beta)|^2$ (see Supplementary Information \ref{methods}), with the on-chip RF power calibrated at each frequency. Because the OSA resolution limits how closely spaced sidebands can be separated, data are shown only where the sidebands are well resolved. This sets the lowest usable modulation frequency, which increases towards shorter wavelengths.

At every wavelength, $V_\pi$ increases  with RF frequency, from $\sim$3.56~V at 5~GHz to $\sim$5.12~V at 39.9~GHz at 1550~nm, and from $\sim$2.33~V at 7.6~GHz to $\sim$3.56~V at 39.9~GHz at 1060~nm. We attribute this increase primarily to the frequency-dependent conductor loss of the gold electrodes, impedance mismatch and RF–optical velocity mismatch over the 2 cm interaction length. Importantly, at any fixed RF frequency, $V_\pi$ is lower at shorter optical wavelengths, and the ratio between wavelengths remains nearly constant across the full 5--40~GHz range. This shows that the RF-dependent factors affect all wavelengths similarly, and that the wavelength dependence of $V_\pi$ reported in Fig.~\ref{fig:fig3} is intrinsic to the electro-optic interaction rather than an artifact of the particular modulation frequencies chosen.

\section{Birefringence-induced polarization hybridization in TFLN}
\label{bi_tfln}

\begin{figure}
\centering
\includegraphics[width= 0.8 \linewidth]{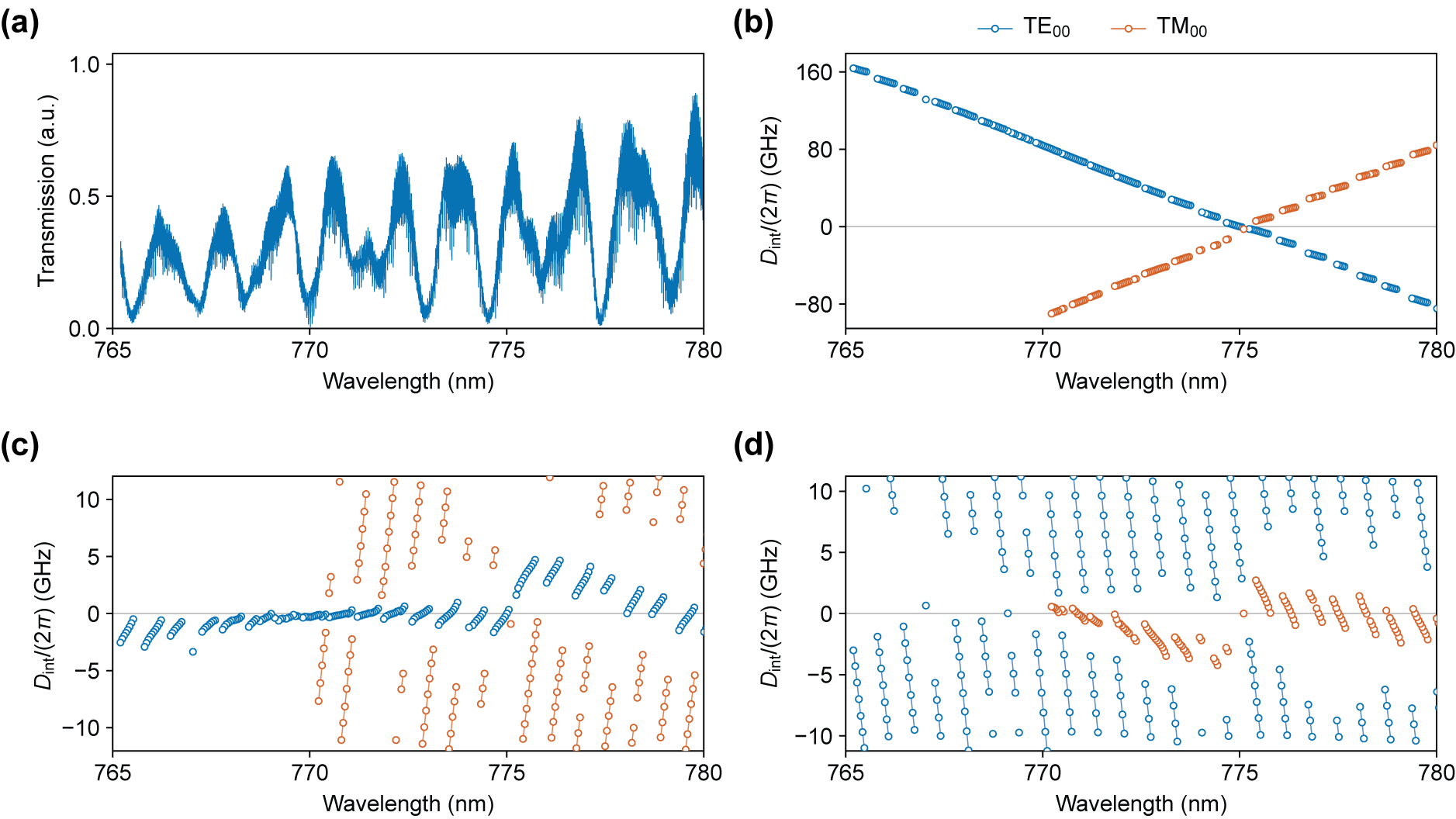} 
\caption{\textbf{TE$_{00}$/TM$_{00}$ mode crossing in an X-cut TFLN racetrack resonator.}
\label{fig:figS6}
\textbf{(a)} Normalized transmission of a racetrack resonator on 400-nm-thick X-cut TFLN from 765 to 780~nm. The resonances sit on a slowly varying background caused by interference between the TE and TM families due to bends in the bus waveguide. 
\textbf{(b)} Integrated dispersion $D_\mathrm{int}/2\pi$ of the TE$_{00}$ (blue) and TM$_{00}$ (orange) families, both referenced to a common $D_1/2\pi = 23.28$~GHz (the mean of the two FSRs) and to a mode at $\sim$775 nm. Because the TE$_{00}$ (TM$_{00}$) FSR is larger (smaller) than $D_1/2\pi$, the two families have opposite slopes. 
\textbf{(c, d)} The same resonances folded with the TE$_{00}$ FSR (24.09~GHz) (c) and the TM$_{00}$ FSR (22.47~GHz) (d). In each panel, the family corresponding to the folding FSR (TE$_{00}$ (c) and TM$_{00}$ (d)) exhibits repeated
shifts from a smooth dispersion curve, caused by coupling to the other mode (TM$_{00}$ (c) and TE$_{00}$ (d)) that crosses the main family at those points.}
\end{figure}

To investigate the effect of polarization hybridization on racetrack resonators, we characterize a racetrack resonator on 400-nm-thick X-cut TFLN near 780~nm, which lies beyond the birefringence limit. The waveguides have an etch depth of 300~nm, a slab thickness of 105~nm, and a sidewall angle of 60$^\circ$, with no top oxide cladding. The racetrack is coupled to a bus waveguide that contains two bends routing light to the two chip facets. The racetrack width is 0.6~$\mu$m in the coupling section and tapers to 1.5~$\mu$m to reduce scattering loss. Figure~\ref{fig:figS6}(a) shows the measured transmission spectrum. The resonances sit on an oscillatory background, which arises from the polarization beating produced by bend-induced conversion and subsequent recombination of TE-like and TM-like components.

The measured free spectral ranges (FSRs) of the fundamental quasi-TE and quasi-TM mode families are 24.09 and 22.47~GHz, respectively, in close agreement with the simulated values of 23.84 and 22.42~GHz. Their FSR difference of 1.62~GHz sets a Vernier period of $\approx 334$~GHz, corresponding to approximately 14 TE$_{00}$ resonances. In the absence of mode coupling, the integrated dispersion of each mode family would follow a smooth parabolic curve (assuming negligible higher-order dispersion). Instead, in the folded integrated dispersion plot (Fig.~\ref{fig:figS6}(c, d)), the resonances form a sawtooth of tilted segments that repeats with approximately the Vernier period. The breaks between segments occur where the folded track of the other family crosses the main family, i.e., where resonances of the two families become nearly degenerate. These periodic perturbations are consistent with hybridization between the fundamental quasi-TE and quasi-TM modes, which we attribute to polarization coupling in the bends of the X-cut racetrack.

\section{Benchmarking against near-visible Kerr microcombs}
\label{benchmark}

\begin{figure}
\centering
\includegraphics[width= 0.5 \linewidth]{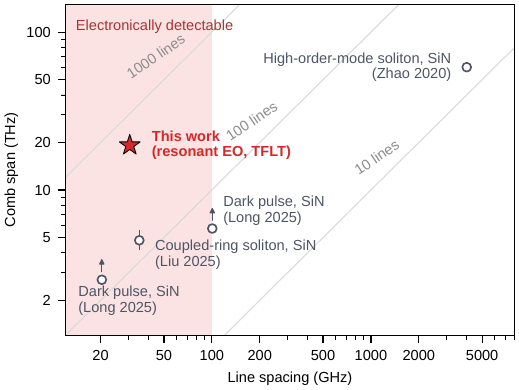} 
\caption{\textbf{Comparison of integrated frequency combs near 780 nm.}
\label{fig:figS5}  
Comb span versus line spacing for the X-cut TFLT resonator-based EOC in this work (red star) and previously reported planar integrated microcombs in the same band (open circles): coupled-ring soliton microcombs \cite{liu2025nearvisible}, self-injection-locked dark-pulse microcombs \cite{long2025darkpulse}, and high-order-mode soliton microcombs \cite{zhao2020visible}, all using Kerr nonlinearity on silicon nitride platforms. Grey diagonal lines mark constant numbers of comb lines (span/spacing). The shaded region indicates repetition rates that are accessible to electronic detection, typically < 100 GHz. Spans of prior work were estimated from the published optical spectra. The error bar on \cite{liu2025nearvisible} reflects uncertainty in estimation, and upward arrows mark lower bounds where the comb extends beyond the plotted wavelength window. }
\end{figure}

We focus this comparison on the 780 nm band, the shorter of our two operating wavelengths, where integrated frequency combs remain comparatively rare (Fig. \ref{fig:figS5}). At these wavelengths, the strong normal material dispersion of common integrated platforms and the increasing optical power thresholds make Kerr comb generation particularly challenging ~\cite{karpov2018photonic, lee2017towards}, and only a handful of planar demonstrations have been reported. Kerr soliton and dark-pulse microcombs operating at electronically detectable line spacings (<100 GHz) \cite{liu2025nearvisible,long2025darkpulse} reach spans of up to $\sim$5 THz, while broader near-visible Kerr combs require THz-scale line spacings that cannot be directly photodetected \cite{zhao2020visible}. In contrast, our resonator-based EOC simultaneously provides an electronically detectable line spacing of 30.495 GHz and a span of $\sim$19 THz ($\sim$630 lines), roughly four times the span of prior detectable-rate combs in this band. Notably, this is achieved without dispersion engineering or a soliton initiation protocol, with the line spacing set directly by the microwave drive.

\end{document}